\documentclass[reprint,aps,prl,nofootinbib,amsmath,amssymb,longbibliography,preprintnumbers]{revtex4-2}
\usepackage{mathtools,bm,booktabs}
\usepackage[colorlinks=true,linkcolor=blue,citecolor=blue,urlcolor=blue]{hyperref}
\hypersetup{pdftitle={An Impact-Parameter Representation of Power Corrections to EEC},pdfauthor={Hao Chen}}
\newcommand{\dd}{\mathrm d}
\newcommand{\EEC}{\mathrm{EEC}}
\newcommand{\LP}{\mathrm{LP}}
\newcommand{\NLP}{\mathrm{NLP}}
\newcommand{\Gc}{\Gamma_{\mathrm{cusp}}}
\newcommand{\Gcol}{\Gamma_{\mathrm c}}
\newcommand{\FP}{\operatorname{FP}}
\newcommand{\cC}{\mathcal C}
\newcommand{\cH}{\mathcal H}
\newcommand{\z}{\zeta}
\begin{document}
\preprint{MIT-CTP 6168}
\title{An Impact-Parameter Representation of Power Corrections to EEC}
\author{Hao Chen}
\email{hao\_chen@mit.edu}
\affiliation{Center for Theoretical Physics - a Leinweber Institute, Massachusetts Institute of Technology, Cambridge, MA 02139, USA}
\begin{abstract}
We derive an integral representation, valid to all orders in perturbation theory, for next-to-leading-power logarithms of the back-to-back energy-energy correlator in $\mathcal N=4$ super Yang--Mills theory. The inputs are the large-spin anomalous dimensions and operator product expansion (OPE) coefficients of twist-two operators. Crossing fixes the enhanced twist-four terms needed for the logarithms from the same data. The integral develops an endpoint divergence from subleading terms in the large-spin expansion. We treat this divergence by applying a single analytic regulator directly to conformal spin and taking the finite part. The perturbative expansion reproduces the known logarithmic towers through N$^3$LL, with fixed-order matching supplying the nonlogarithmic terms. Our construction provides a new large-spin perspective on the origin and all-order treatment of endpoint divergences in the subleading-power resummation of collider observables.
\end{abstract}
\maketitle

\paragraph{Introduction.}
The energy-energy correlator (EEC) measures the energy-weighted angular distribution of particle pairs in $e^+e^-$ annihilation~\cite{Basham:1978bw}. In the back-to-back limit, the EEC probes dijet recoil, and its leading-power (LP) contribution features Sudakov double logarithms. Transverse-momentum-dependent (TMD) factorization~\cite{Collins:1981uk,Boussarie:2023izj} separates the LP EEC into hard, jet, and soft functions~\cite{Moult:2018jzp} and underlies precision QCD predictions~\cite{deFlorian:2004mp,Tulipant:2017ybb,Aglietti:2024xwv,Ebert:2020sfi,Duhr:2022yyp,Moult:2022xzt}. Accounting for the first perturbative power correction can improve the accuracy of QCD predictions used in comparisons with data and in extractions of the strong coupling $\alpha_s$~\cite{Electron-PositronAlliance:2025fhk,Aglietti:2026bhu}. As at LP, the next-to-leading-power (NLP) contribution is double-logarithmically enhanced, as seen in fixed-order calculations in QCD~\cite{Dixon:2018qgp} and $\mathcal N=4$ super Yang--Mills (SYM) theory~\cite{Belitsky:2013ofa,Henn:2019gkr}. Resumming these large logarithms at NLP encounters endpoint divergences familiar from subleading-power factorization~\cite{Liu:2019oav,Liu:2020tzd,Liu:2020wbn,Beneke:2022obx}.

In a conformal theory, the EEC follows from a Lorentzian four-point correlator by light-transforming the stress tensors into detectors and Fourier transforming the source separation~\cite{Hofman:2008ar,Belitsky:2013xxa,Belitsky:2013bja}. In $\mathcal N=4$ SYM, we take the source to be the half-BPS scalar $O$ of the stress-tensor multiplet, with timelike momentum $q=(Q,\vec 0)$. The detectors are the energy flow operators $\mathcal E(\hat n)=\lim_{r\to\infty}r^2\int_0^\infty\dd t\,\hat n^iT^{0i}(t,r\hat n)$, and $\chi$ is their opening angle, with $\cos\chi=\hat n_1\cdot\hat n_2$. The EEC per unit $\cos\chi$ is then~\cite{Belitsky:2013ofa}
\begin{equation}
 \begin{aligned}
 \EEC(\chi)={}&\frac{8\pi^2}{Q^2\sigma_{\text{tot}}}\int\dd^4x\,e^{iq\cdot x}
 \\&\times\langle O^\dagger(x)\,\mathcal E(\hat n_1)\mathcal E(\hat n_2)\,O(0)\rangle,
 \end{aligned}\label{eq:eec-def}
\end{equation}
where $\sigma_{\text{tot}}=\int\dd^4x\,e^{iq\cdot x}\langle O^\dagger(x)O(0)\rangle$ is the total cross section for the source $O$. In the collinear limit, the light-ray operator product expansion (OPE)~\cite{Kravchuk:2018htv,Kologlu:2019mfz} matches products of detectors onto light-ray operators. In the back-to-back limit, Ref.~\cite{Korchemsky:2019nzm} derived the LP Sudakov resummation from the large-spin asymptotics of the twist-two data in the local four-point correlator~\cite{Alday:2013cwa}. The LP term takes the integral form~\cite{Belitsky:2013ofa}
\begin{equation}
 \EEC_{\LP}(y,a)=\frac{\cH(a)}{8y}\int_0^\infty\dd b\,b\,J_0(b)\,
 e^{-\Gc(a)\ell_b^2/2+\Gcol(a)\ell_b}.\label{eq:lp-korchemsky}
\end{equation}
Here $y=(1+\cos\chi)/2$, $\ell_b=\log(yb_0^2/b^2)$ with $b_0=2e^{-\gamma_E}$, and $J_0$ is the Bessel function of the first kind. The dimensionless variable $b$ is a rescaling of the TMD impact parameter conjugate to transverse recoil. The hard factor $\cH$ and the cusp and collinear anomalous dimensions $\Gc$ and $\Gcol$ are functions of the coupling $a$, read off from the leading large-spin anomalous dimensions and OPE coefficients of twist-two operators. In perturbative QCD, related work factorized the four-current correlator in the sequential light-cone limit~\cite{Chen:2025ffl} and used the Wilson--Fisher fixed point to light-transform it, obtaining the two-loop back-to-back charge--charge correlation~\cite{Chen:2026lsc}.

The twist-two data are constrained by crossing, through the light-cone bootstrap and Lorentzian inversion~\cite{Fitzpatrick:2012yx,Komargodski:2012ek,Caron-Huot:2017vep}, and by reciprocity~\cite{Dokshitzer:2005bf,Basso:2006nk,Alday:2015eya}. Large-spin perturbation theory and twist conformal blocks provide systematic tools for solving crossing in perturbation theory~\cite{Alday:2013cwa,Alday:2015ota,Alday:2016mxe,Alday:2015ewa,Alday:2016njk,Alday:2016jfr,Henriksson:2017eej}. Using these methods in $\mathcal N=4$ SYM, Ref.~\cite{Chen:2023wah} resummed the leading and next-to-leading logarithms at NLP. The LP and NLP towers through N$^3$LL, including nonplanar terms, and the plateau from weak to strong coupling are presented in Ref.~\cite{Chen:2026lic}.

In this Letter, we construct the NLP counterpart of the Sudakov integral in Eq.~\eqref{eq:lp-korchemsky} by analytically regulating conformal spin and taking the finite part. The $1/J^2$ corrections to twist-two exchange identify the singular sector and permit a single integral representation for the NLP back-to-back logarithms to all orders in perturbation theory. At order $a^n$, the N$^k$LL tower consists of the terms proportional to $L_y^{2n-1-k}$, where $L_y=\log y$ and $a$ is the coupling defined below. The Supplemental Material gives the logarithmic towers through N$^3$LL and shows how crossing fixes the four-loop OPE logarithm needed at this accuracy. Fixed-order matching supplies the NLP constants.

\paragraph{Conventions and conformal data.}
We work in $SU(N_c)$ $\mathcal N=4$ super Yang--Mills theory and normalize the EEC per unit $\cos\chi$ as in Refs.~\cite{Belitsky:2013ofa,Korchemsky:2019nzm}. The same observable is studied in Refs.~\cite{Chen:2023wah,Chen:2026lic}. The distributions in Ref.~\cite{Chen:2026lic} are given per $\dd z$, with $z=(1-\cos\chi)/2$, and are twice as large. The factor $8\pi^2$ in Eq.~\eqref{eq:eec-def} accounts for integrating over both detector directions at fixed $\cos\chi$. Energy conservation gives the Ward identity $\int_{-1}^{1}\dd\cos\chi\,\EEC=1$, which requires the endpoint distributions at $\cos\chi=\pm1$. Without these contact terms, the one-loop result is $\EEC=-a\log y/[4y(1-y)^2]+O(a^2)$~\cite{Belitsky:2013ofa,Korchemsky:2019nzm}, with $a=g_{\rm YM}^2N_c/(4\pi^2)$. We use $y=1-z$ and $L_y=\log y$ and consider the ordinary function at $0<y\ll1$, away from the contact term at $y=0$.

Superconformal symmetry relates the detector correlator in Eq.~\eqref{eq:eec-def} to the four-point function of the source $O$, the protected half-BPS scalar of dimension two in the $\mathbf{20}'$ of $SU(4)_R$~\cite{Belitsky:2013xxa,Belitsky:2013bja}. Following Ref.~\cite{Chen:2023wah}, we write the reduced correlator as $\Phi=(v/u^3)\mathcal F$, with cross ratios $u=x_{12}^2x_{34}^2/(x_{13}^2x_{24}^2)$ and $v=x_{14}^2x_{23}^2/(x_{13}^2x_{24}^2)$, where $\mathcal F$ is the scalar function in the relevant superconformal block expansion. For the twist-two family in this expansion, define
\begin{equation}
 \bar h_\ell=\ell+3+\frac{\gamma_\ell}{2},\qquad
 J^2=\bar h_\ell(\bar h_\ell-1),\qquad \mathcal{L}_J=\log J+\gamma_E.
\end{equation}
Here $\gamma_\ell$ is the twist-two anomalous dimension, and $J^2$ is the eigenvalue of the quadratic Casimir of the collinear $SL(2,\mathbb R)$ on a block of weight $\bar h_\ell$. The conformal spin $J$ is the natural large-spin variable. Crossing and reciprocity constrain the large-spin expansion directly in $J$~\cite{Basso:2006nk,Alday:2015eya}. At leading power, the spin sum as $v\to0$ is dominated by $J\sim v^{-1/2}$~\cite{Fitzpatrick:2012yx,Komargodski:2012ek}. The cusp and collinear anomalous dimensions, $\Gc$ and $\Gcol$, enter the large-spin data as
\begin{align}
 \gamma_\ell&=2\Gc\mathcal{L}_J+\Gcol+J^{-2}B(\mathcal{L}_J)+\cdots,\label{eq:spin-data}\\
 \frac{\Gamma(2\bar h_\ell-1)}{\Gamma(\bar h_\ell)^2}a_{2,\ell}
 &=C_0(\mathcal{L}_J)\left[1+\frac{\Gc}{J}+\frac{\cC(\mathcal{L}_J)}{J^2}+\cdots\right],\label{eq:ope-data}
\end{align}
where $a_{2,\ell}$ is the squared OPE coefficient, $C_2(\mathcal{L}_J)$ is the coefficient of $J^{-2}$ in the weighted OPE data on the left-hand side, and $\cC(\mathcal{L}_J)=C_2(\mathcal{L}_J)/C_0(\mathcal{L}_J)$. The leading OPE function is the large-spin result of Ref.~\cite{Alday:2013cwa}, expressed in the normalization of Eq.~\eqref{eq:ope-data}:
\begin{equation}
 \begin{aligned}
 C_0(\mathcal{L}_J)={}&\cH e^{-(2\gamma_E\Gc+\Gcol)\mathcal{L}_J-\gamma_E\Gcol}
 \\[-1pt]&\times\Gamma\!\left(1-\frac{\Gcol}{2}-\Gc\mathcal{L}_J\right)^2.
 \end{aligned}\label{eq:c0}
\end{equation}
We represent the Gamma factor in Eq.~\eqref{eq:c0} through the Bessel moment
\begin{equation}
 \int_0^\infty\frac{\dd t}{t}\,f(t)\,t^{-s}=\Gamma(1-s)^2,
 \qquad \operatorname{Re}s<1,\label{eq:c0-int}
\end{equation}
with $f(t)=2tK_0(2\sqrt t)$ and the modified Bessel function $K_0$. The spin-independent factor $\cH$ fixes the leading OPE normalization. Reciprocity, which follows from crossing, excludes an independent $J^{-1}$ term in Eq.~\eqref{eq:spin-data} and fixes the coefficient $\Gc/J$ in Eq.~\eqref{eq:ope-data}~\cite{Alday:2015eya}. At the next order in inverse spin, $B$ and $\cC$ supply conformal data beyond the LP quantities $\Gc$, $\Gcol$, and $\cH$. Within the large-spin expansion in Eq.~\eqref{eq:phi-nlp} below, crossing fixes the leading spin logarithms of $\cC$ to all orders,
\begin{equation}
 \cC(\mathcal L_J)\big|_{a^n\mathcal L_J^{n-1}}=\z_n/3,\qquad n\ge2,\label{eq:c-ll}
\end{equation}
where the bar denotes the coefficient of the indicated monomial (see Supplemental Material).

\paragraph{Crossing-symmetric correlator.}
Set $\kappa=e^{-2\gamma_E}=b_0^2/4$ and define
\begin{align}
 \Lambda_u&=\log\frac{u\kappa}{t_1},\qquad
 \Lambda_v=\log\frac{v\kappa}{t_2},\\
 S(U,V)&=e^{-\Gc\log(U\kappa)\log(V\kappa)/2+\Gcol\log(UV\kappa^2)/2}.
\end{align}
With $\int\dd\mu=\int_0^\infty(\dd t_1/t_1)(\dd t_2/t_2)f(t_1)f(t_2)$, the LP contribution reads~\cite{Alday:2013cwa}
\begin{equation}
 \Phi_{\LP}(u,v)=\frac{\cH}{2}\int\dd\mu\,
 S\!\left(\frac{u}{t_1},\frac{v}{t_2}\right).\label{eq:phi-lp}
\end{equation}
This representation makes the crossing symmetry $\Phi_{\LP}(u,v)=\Phi_{\LP}(v,u)$ manifest as $u,v\to0$. The $t_1$ integral uses Eq.~\eqref{eq:c0-int} for the Gamma factor in $C_0$. The $t_2$ integral replaces the large-spin sum with $t_2=vJ^2$, so $\mathcal{L}_J=-\Lambda_v/2$. The twist-two factor $u^{\Gc\mathcal{L}_J+\Gcol/2}$ combines with the integrand of $C_0$ in Eqs.~\eqref{eq:c0} and \eqref{eq:c0-int} to give $S(u/t_1,v/t_2)$. The derivation of Eq.~\eqref{eq:lp-korchemsky} in Ref.~\cite{Korchemsky:2019nzm} starts from Eq.~\eqref{eq:phi-lp}. The free term in $\Phi_{\LP}$ gives only endpoint distributions in the EEC and is subtracted from $\Phi$ in the convention of Ref.~\cite{Chen:2023wah}.

The terms at first subleading power needed for the EEC logarithms are
\begin{align}
 \Phi_{\NLP}(u,v)
 &=\frac{\cH v}{2}\FP_{\alpha=0}\int\dd\mu\,
 S\!\left(\frac{u}{t_1},\frac{v}{t_2}\right)
 \nonumber\\
 &\quad\times\left[q_0+\frac{(t_2/v)^{\alpha/2}}{t_2}q_1\right]
 +(u\leftrightarrow v).\label{eq:phi-nlp}
\end{align}
The two kernels are
\begin{align}
 q_0&=2+\frac{5\Gcol}{6}-\frac{\Gc}{3}\Lambda_u-\frac{\Gc}{2}\Lambda_v,\\
 q_1&=-\frac{\Gc}{6}\Lambda_u+\frac{\Gcol}{6}-\Gc^2
 \nonumber\\&\quad+\frac12 B\!\left(-\frac{\Lambda_v}{2}\right)\log u
 +\cC\!\left(-\frac{\Lambda_v}{2}\right).\label{eq:q1}
\end{align}
The second term in Eq.~\eqref{eq:phi-nlp} exchanges the external cross ratios $u\leftrightarrow v$ in the integrated first term. Writing its integrand with the same $S(u/t_1,v/t_2)$ requires relabeling $t_1\leftrightarrow t_2$. Crossing fixes this term through the same functions $B$ and $\cC$~\cite{Chen:2023wah}, determining the enhanced twist-four terms that contribute to the NLP back-to-back logarithms in the EEC. The kernel $q_0$ depends only on LP data, whereas $q_1$ also contains $B$ and $\cC$. The factor $1/t_2$ accompanies inverse-Casimir terms since $J^{-2}=v/t_2$. The contribution $(-\Gc\Lambda_u+\Gcol)/(6t_2)$ also follows from the $K_1$ term in Eq.~(3.26) of Ref.~\cite{Henriksson:2017eej}, by integration by parts using $\partial_xK_0(2x)=-2K_1(2x)$ with $x=\sqrt{t_2}$. In terms of $x$, the factor $1/t_2$ produces an integration kernel proportional to $K_0(2x)\,\dd x/x$ up to logarithms, making the $q_1$ term sensitive to the endpoint.

The original discrete spin sum is finite at fixed nonzero cross ratios. The divergence at $x=0$ arises from extending the large-spin expansion in the continuum integral to the lower endpoint. Since $x=\sqrt vJ$ and $v\ll1$, this endpoint region still contains large spins, $1\ll J\ll v^{-1/2}$. We introduce the analytic regulator in Eq.~\eqref{eq:phi-nlp} directly on the conformal spin,
\begin{equation}
 J^\alpha=(t_2/v)^{\alpha/2}.\label{eq:regulator}
\end{equation}
The finite part $\FP_{\alpha=0}$ extracts the coefficient of $\alpha^0$ after analytic continuation and integration, order by order in $a$. The dimensionless factor $v^{-\alpha/2}$ stays inside the finite part, since its product with a pole $\alpha^{-k}$ contributes $(-\tfrac12\log v)^k/k!$. The representation is therefore defined perturbatively.

\paragraph{Energy correlations at next-to-leading power.}
The detector transform produces integrals over the dimensionless variable $b$ with the Bessel kernel $J_0(b)$, as in Eq.~\eqref{eq:lp-korchemsky}. Define
\begin{align}
 r&=\frac{4y}{b^2},\qquad \ell_b=\log(r\kappa),\\
 S_b&=e^{-\Gc\ell_b^2/2+\Gcol\ell_b},\quad
 X=\frac{\Gc\ell_b-\Gcol}{2}.
\end{align}
Since $r\kappa=yb_0^2/b^2$, $\ell_b$ and $S_b$ coincide with the logarithm and Sudakov factor in Eq.~\eqref{eq:lp-korchemsky}. With $A(L_y,a)=y\,\EEC_{\LP}(y,a)$, write
\begin{equation}
 \EEC(y,a)=\frac{A(L_y,a)}{y}+\EEC_{\NLP}(L_y,a)
 +O(y).\label{eq:eec-expand}
\end{equation}
The LP coefficient is $A(L_y,a)=-aL_y/4+a^2(L_y^3/8+\pi^2L_y/16+\z_3/8)+O(a^3)$~\cite{Korchemsky:2019nzm}. At NLP,
\begin{multline}
 \EEC_{\NLP}(L_y,a)=\Big[(2+\partial_{L_y})A(L_y,a)\\
 +\cH\FP_{\alpha=0}\int_0^\infty\frac{\dd b}{b}\,J_0(b)S_b
 \left(R_0+r^{-\alpha/2}R_1\right)\Big]_{\log}\\
 +c_{\NLP}(a),\label{eq:eec-nlp}
\end{multline}
where
\begin{align}
 R_0={}&X^2\left(2+\frac{5\Gcol}{6}-\frac{5\Gc}{6}\ell_b\right)+\Gc X,\label{eq:r0}\\
 R_1={}&-\frac{\Gc}{6}\ell_b+\frac{\Gcol}{6}-\Gc^2+\cC(-\ell_b/2)
 \nonumber\\
 &+B(-\ell_b/2)\left[\frac{\ell_b}{2}+\gamma_E+\psi(1+X)\right].\label{eq:r1}
\end{align}
The projection $[\cdots]_{\log}$ keeps the positive powers of $L_y$ at each order in $a$. The enhanced large-spin data do not determine the remaining constant $c_{\NLP}(a)$~\cite{Chen:2023wah}, which is fixed by matching to the EEC at fixed order. Here $\psi=\Gamma'/\Gamma$ is the digamma function.

The first term in Eq.~\eqref{eq:eec-nlp} arises from expanding the detector transform of $\Phi_{\LP}$ beyond its leading term $A/y$ in Eq.~\eqref{eq:eec-expand}. At order $y^0$, the factor $(1-y)^{-2}$ in that transform gives $2A$, and the factor $r/(1-y)$ gives $\partial_{L_y}A$ because $\log[r\kappa/(1-y)]=\ell_b+y+O(y^2)$. Under the light transform, the regular $q_0$ term of Eq.~\eqref{eq:phi-nlp} gives $R_0$ and its spin-regulated $q_1/t_2$ term gives $r^{-\alpha/2}R_1$, both including the crossing-related contributions. The kernel $R_0$ depends only on LP data. The regulated kernel $R_1$ also contains $B$ and $\cC$. The Bessel moments use the same analytic-continuation prescription as the correlator.

\paragraph{Fixed-order examples.}
Using the input listed in the Supplemental Material gives
\begin{equation}
 \EEC_{\NLP}(L_y,a)=c_{\NLP}(a)+\sum_{n\ge1}a^n\mathcal E_n(L_y),
\end{equation}
where the first three logarithmic polynomials are
\begin{align}
 \mathcal E_1(L_y)&=-\frac{L_y}{2},\\
 \mathcal E_2(L_y)&=\frac{L_y^3}{6}+\frac{3L_y^2}{16}
 +\left(\frac14+\frac{\pi^2}{6}\right)L_y,\\
 \mathcal E_3(L_y)&=-\frac{3L_y^5}{80}-\frac{L_y^4}{12}
 -\frac{12+19\pi^2}{288}L_y^3
 \nonumber\\
 &\quad+\frac{2-3\pi^2-28\z_3}{32}L_y^2
 \nonumber\\
 &\quad-\frac{30\pi^2+43\pi^4+180(2+3\z_3)}{720}L_y.
 \label{eq:examples}
\end{align}
Matching to the exact one- and two-loop EEC~\cite{Belitsky:2013ofa} gives
\begin{equation}
 c_{\NLP}(a)=\frac{a^2}{48}\Big[-36+\pi^2(18\log 2-1)+15\z_3\Big]+O(a^3),
 \label{eq:nlp-matching}
\end{equation}
where the one-loop constant vanishes. Since the projection in Eq.~\eqref{eq:eec-nlp} removes the integral's constant term, $c_{\NLP}$ is the full fixed-order constant. The Supplemental Material compares this convention with one in which the generic series also extend to the nonlogarithmic boundary terms and only the remaining fixed-order difference is matched.

The two-loop logarithms in $\mathcal E_2$ agree with the full-angle result~\cite{Belitsky:2013ofa}, whose constant term supplies Eq.~\eqref{eq:nlp-matching}. At three loops, the LP logarithms and the four highest NLP logarithms agree with the known endpoint expansions~\cite{Henn:2019gkr,Chen:2023wah,Chen:2026lic}. The Supplemental Material gives the LP and NLP coefficients through N$^3$LL at general order.

Taking $y\to0$ in the Sudakov-weighted NLP expression of Eq.~\eqref{eq:eec-nlp} before its formal weak-coupling expansion, as detailed in the Supplemental Material, gives the plateau $P_{\NLP}(a)=\sqrt{\pi/2}\,\sqrt a/4+a/12+O(a^{3/2})$. With $a=4g^2$ and a factor of two from the normalization, this confirms the $O(g)$ contribution in Eq.~(60) of Ref.~\cite{Dempsey:2025yiv} and Eq.~(4) of Ref.~\cite{Chen:2026lic}. Through $O(a)$, the same Sudakov-weighted expansion thus connects the resummed NLP logarithms at $aL_y^2=O(1)$ smoothly to the finite $y\to0$ limit.

\paragraph{Endpoint divergences and factorization.}
The endpoint singularity above arises from the noncommutativity of expansion and integration, a difficulty also encountered in subleading-power soft-collinear factorization. Additional operator mixing and radiative functions arise beyond leading power~\cite{Moult:2018jjd,Moult:2019mog}. In threshold Drell--Yan factorization, expanding the separate functions around four dimensions before convolution can make the convolution divergent~\cite{Beneke:2019oqx}. Endpoint subtractions and refactorization conditions address related obstructions in Higgs decay~\cite{Liu:2019oav,Liu:2020tzd,Liu:2020wbn}; soft-quark and off-diagonal thrust studies further illustrate their impact on subleading logarithmic resummation~\cite{Moult:2019uhz,Beneke:2022obx}. Subleading-power rapidity divergences have been analyzed for transverse-momentum observables~\cite{Ebert:2018gsn}.

Here the discrete spin sum converges at fixed cross ratios. Extending its continuum large-spin expansion to the lower endpoint generates the divergence, as in the large-spin integrals of Ref.~\cite{Alday:2015ewa}. We implement the analytic continuation of inverse-spin powers~\cite{Chen:2023wah} with a fixed regulator on conformal spin. Its image under the detector transform, $r^{-\alpha/2}=(4y)^{-\alpha/2}b^\alpha$, turns the endpoint poles into angular logarithms without an auxiliary scale. These logarithms provide a benchmark for an NLP factorization of the EEC.

\paragraph{Outlook.}
The corresponding subleading-power factorization would require soft and collinear matrix elements whose renormalization and endpoint subtractions reproduce the finite part in conformal spin. It would be interesting to relate this regulator to refactorization and other endpoint treatments~\cite{Liu:2019oav,Liu:2020tzd,Liu:2020wbn,Beneke:2022obx}. A QCD extension must account for running coupling, the tensor structures of the two-current, two-stress-tensor correlator, and its subleading OPE data. The Wilson--Fisher fixed point offers a setting for its light transform~\cite{Chen:2026lsc}. Higher-loop EEC calculations can test the predicted back-to-back logarithms and fix the matching constants. N$^4$LL resummation already probes the $a^4\mathcal{L}_J^2$ term in $\cC$, below the leading spin logarithm fixed by crossing. Understanding the all-order structure of $B$ and $\cC$ would clarify subleading large-spin dynamics in gauge theory and determine all NLP logarithms. The next angular power brings in genuine higher-twist OPE data alongside further inverse-spin corrections and their crossing completion.

\begin{acknowledgments}
\textit{Acknowledgments}---I thank Ian Moult, Iain Stewart, Bo Wang, Sasha Zhiboedov, and Hua Xing Zhu for helpful discussions. I also thank Hua Xing Zhu for suggesting the title.
HC is supported by the U.S. Department of Energy, Office of Science, Office of Nuclear Physics under grant Contract Number~DE-SC0011090.
\end{acknowledgments}

\textit{AI use disclosure}---GPT-5.6 Sol and GPT-6.2 Sol assisted with the calculation of explicit examples. Claude Opus 5.5 helped develop and revise the main text under the author's direction, prepared the initial draft of the Supplemental Material, and independently checked the plateau derivation.

\onecolumngrid
\clearpage
\appendix
\renewcommand{\theequation}{S\arabic{equation}}
\setcounter{equation}{0}
\section*{Supplemental Material}
\section{Perturbative input}
\label{app:coefficients}
We collect the input for Eqs.~\eqref{eq:phi-nlp} and \eqref{eq:eec-nlp} in the convention $a=g_{\rm YM}^2N_c/(4\pi^2)$,
\begin{align}
 \Gc&=a-\frac{\pi^2}{12}a^2+\frac{11\pi^4}{720}a^3
 -a^4\left[\frac{73\pi^6}{20160}+\frac{\z_3^2}{8}
 +\frac{1}{N_c^2}\left(\frac{31\pi^6}{5040}+\frac{9\z_3^2}{4}\right)\right]+O(a^5),\label{eq:input-cusp}\\
 \Gcol&=-\frac32\z_3a^2+\left(\frac{\pi^2\z_3}{12}+\frac52\z_5\right)a^3\nonumber\\
 &\quad+a^4\left[-\frac{7\pi^4\z_3+50\pi^2\z_5+2625\z_7}{480}
 +\frac{2\pi^4\z_3-150\pi^2\z_5-7875\z_7}{240N_c^2}\right]+O(a^5),\label{eq:input-gamma}\\
 \cH&=1-\frac{\pi^2}{6}a+\frac{\pi^4}{18}a^2
 -\left(\frac{17\z_3^2}{12}+\frac{197\pi^6}{10080}\right)a^3+O(a^4).\label{eq:input-hard}
\end{align}
The four-loop cusp coefficient in Eq.~\eqref{eq:input-cusp} comes from Ref.~\cite{Henn:2019swt}, with $a=\alpha_sN_c/\pi$. We take the planar part of $\Gcol$ and the hard factor $\cH$ from Ref.~\cite{Korchemsky:2019nzm}. The nonplanar four-loop coefficient of $\Gcol$ comes from the constant term in the large-spin expansion of the twist-two anomalous dimension in Ref.~\cite{Kniehl:2024tvd}.

The inverse-spin coefficients $B$ and $\cC$ are expressed in terms of $\mathcal{L}_J=\log J+\gamma_E$,
\begin{align}
 B(\mathcal{L}_J)&=\frac a3+\left(\frac12-\frac{\pi^2}{36}\right)a^2
 +\left(-\frac{\pi^2}{12}\mathcal{L}_J+\frac{11\pi^4}{2160}\right)a^3
 +4A_4a^4\mathcal{L}_J^2+O(a^4\mathcal{L}_J,a^5),\label{eq:input-b}\\
 A_4&=-\frac{\pi^2}{48}-\frac{\z_3}{4}
 -\frac{\pi^2/4+3\z_3}{N_c^2},\label{eq:a4}\\
 \cC(\mathcal{L}_J)&=a^2\left[\frac{\pi^2}{18}\mathcal{L}_J+\frac12-\frac{\pi^2}{12}+\frac{\z_3}{4}\right]
 +a^3\left[\frac{\z_3}{3}\mathcal{L}_J^2
 +\left(\frac12-\frac{\pi^2}{12}-\frac{\pi^4}{108}-\z_3\right)\mathcal{L}_J+c_{30}\right]
 +\frac{\pi^4}{270}a^4\mathcal{L}_J^3+O(a^4\mathcal{L}_J^2,a^5),\label{eq:input-c}\\
 c_{30}&=1+\frac{\z_3}{3}+\frac{\pi^4}{48}-\frac{\pi^2}{6}
 -\frac{\pi^2\z_3}{18}-\frac{5\z_5}{12}.
\end{align}
The terms of $B$ and $\cC$ through three loops follow from the twist-two anomalous dimensions and OPE data of Refs.~\cite{Kotikov:2004er,Eden:2012rr}, converted to the full Casimir and normalization of Eqs.~\eqref{eq:spin-data} and \eqref{eq:ope-data}. Although subleading in spin logarithms, the constant at $a^2$ and the linear term at $a^3$ in Eq.~\eqref{eq:input-c} contribute to the NNLL and N$^3$LL towers, respectively. After conversion to our coupling, the $a^4\mathcal L_J^2$ term in $B$ agrees with the planar reciprocity kernel of Ref.~\cite{Beccaria:2009vt}, including the wrapping contribution determined in Ref.~\cite{Bajnok:2008qj}, and the nonplanar large-spin result of Ref.~\cite{Kniehl:2024tvd}, building on Ref.~\cite{Kniehl:2021ysp}. The $a^4\mathcal{L}_J^3$ term in $\cC$ is fixed by crossing, as shown in the section on leading OPE logarithms. The four-loop terms in Eqs.~\eqref{eq:input-cusp} and \eqref{eq:input-gamma} and the omitted terms in Eqs.~\eqref{eq:input-b} and \eqref{eq:input-c} affect only towers beyond N$^3$LL.

\section{Logarithmic towers}
We define the tower coefficients by
\begin{equation}
 A(L_y,a)=\sum_{n,m}a^nA_{n,m}L_y^m,\qquad
 [\EEC_{\NLP}]_{\log}=\sum_{n,m\ge1}a^nB_{n,m}L_y^m.
\end{equation}
We call $L_y^{2n-1},L_y^{2n-2},L_y^{2n-3},L_y^{2n-4}$ the LL, NLL, NNLL, and N$^3$LL towers, respectively. At leading power the coefficients are
\begin{equation}
 A_{n,2n-1}=\frac{(-1)^n}{2^{n+1}(n-1)!},\quad A_{n,2n-2}=0,\quad
 A_{n,2n-3}=\frac{(-1)^n\pi^2(n+1)}{3\cdot2^{n+2}(n-2)!},\quad
 A_{n,2n-4}=\frac{(-1)^n\z_3(2n-3)(8n-13)}{3\cdot2^{n+1}(n-2)!}.
 \label{eq:lp-towers}
\end{equation}
The first two apply for $n\ge1$ and the last two for $n\ge2$. At NLP,
\begin{align}
 B_{n,2n-1}&=\frac{(-1)^n n}{2^n(2n-1)(n-1)!},\qquad n\ge1,\\
 B_{n,2n-2}&=\frac{(-1)^n(7n-5)}{12\cdot2^n(n-1)!},\qquad n\ge2,\\
 B_{n,2n-3}&=\frac{(-1)^n}{2^n(2n-3)(n-2)!}\left[1
 +\frac{\pi^2(2n^2+n-2)}{12}\right],\qquad n\ge2,\\
 B_{n,2n-4}&=\frac{(-1)^n}{2^n(n-2)!}\left[-\frac12
 +\frac{\pi^2}{72}\left(7n^2-2n-3+\frac{36(n-3)}{N_c^2}\right)
 +\frac{\z_3}{6}\left(16n^2-39n+15+\frac{36(n-3)}{N_c^2}\right)\right],
 \quad n\ge3.\label{eq:nlp-n3ll}
\end{align}
At $n=3$, Eq.~\eqref{eq:nlp-n3ll} reproduces the $L_y^2$ coefficient in Eq.~\eqref{eq:examples}. At $n=2$, fixed-order matching gives the $L_y^0$ term in Eq.~\eqref{eq:nlp-matching}.

The NLP expansion through six loops at N$^3$LL, with two-loop matching, is
{\small
\begin{align}
 \EEC_{\NLP}(L_y,a)
 &=-\frac{aL_y}{2}
 +a^2\left[\frac{L_y^3}{6}+\frac{3L_y^2}{16}
 +\left(\frac14+\frac{\pi^2}{6}\right)L_y
 +\frac{-36+\pi^2(18\log 2-1)+15\z_3}{48}\right]\nonumber\\
 &\quad+a^3\left[-\frac{3L_y^5}{80}-\frac{L_y^4}{12}
 -\frac{12+19\pi^2}{288}L_y^3
 +\frac{2-3\pi^2-28\z_3}{32}L_y^2+O(L_y)\right]\nonumber\\
 &\quad+a^4\left[\frac{L_y^7}{168}+\frac{23L_y^6}{1152}
 +\frac{6+17\pi^2}{960}L_y^5
 +\frac{-36+101\pi^2+1380\z_3+36(\pi^2+12\z_3)/N_c^2}{2304}L_y^4
 +O(L_y^3)\right]\nonumber\\
 &\quad+a^5\left[-\frac{5L_y^9}{6912}-\frac{5L_y^8}{1536}
 -\frac{12+53\pi^2}{16128}L_y^7
 +\frac{6-27\pi^2-440\z_3-12(\pi^2+12\z_3)/N_c^2}{2304}L_y^6
 +O(L_y^5)\right]\nonumber\\
 &\quad+a^6\Bigg[\frac{L_y^{11}}{14080}+\frac{37L_y^{10}}{92160}
 +\frac{3+19\pi^2}{41472}L_y^9\nonumber\\
 &\hspace{2.5cm}+\frac{-12+79\pi^2+1428\z_3+36(\pi^2+12\z_3)/N_c^2}{36864}L_y^8
 +O(L_y^7)\Bigg]+O(a^7).
 \label{eq:n3ll-sequence}
\end{align}}
After conversion to our normalization, Eqs.~(32) and (33) of Ref.~\cite{Chen:2026lic} agree with the LP and NLP towers, including the first nonplanar NLP term, $a^4L_y^4$ in Eq.~\eqref{eq:n3ll-sequence}.

\section{Leading OPE logarithms}
At fixed $u$, each power of $L_v=\log v$ from $v^{\gamma/2}$ in the crossed-channel OPE costs at least one order in $a$. Every coefficient of $u^0(\log u)^i$ at order $a^n$ therefore has at most $n$ powers of $L_v$. At $u^0$, only direct-channel twist two contributes~\cite{Chen:2023wah}, and the crossed term in Eq.~\eqref{eq:phi-nlp} starts at order $u$.

The direct term of Eq.~\eqref{eq:phi-nlp} therefore supplies the enhanced logarithms $vL_v^p$ with $p\ge2$ at $u^0$. Its $q_0$ part has a regular $t_2$ moment with at most $n$ powers of $L_v$ at order $a^n$, so higher powers come from $q_1$. There the $t_1$ integral leaves the prefactor $u^sM(s)e^{-\Gcol\mathcal L_J}$ over $t_2$, with $M(s)=e^{-2\gamma_E s}\Gamma(1-s)^2$ and $s=\Gc\mathcal L_J+\Gcol/2$, times
\begin{equation}
 \cC+\frac{\Gc}{3}\left[\gamma_E+\psi(1-s)\right]+\frac{\Gcol}{6}-\Gc^2+\frac12\Big(B-\frac{\Gc}{3}\Big)\log u.\label{eq:direct-v-kernel}
\end{equation}
With $\mathcal L_J=\frac12\log[t_2/(v\kappa)]$, the regulated $t_2$ moment is
\begin{equation*}
 \int_0^\infty\frac{\dd t_2}{t_2^2}\,f(t_2)\Big(\frac{t_2}{v}\Big)^{\alpha/2}e^{\beta\mathcal L_J}
 =v^{-\alpha/2}(v\kappa)^{-\beta/2}\,\Gamma\Big(\frac{\alpha+\beta}{2}\Big)^2.
\end{equation*}
Expanding in $\beta$ at fixed $\alpha$ and taking the finite part at $\alpha=0$, the double pole $4/(\alpha+\beta)^2$ maps a term $k\,a^n\mathcal L_J^m$ of Eq.~\eqref{eq:direct-v-kernel}, with the factor $v/2$ of Eq.~\eqref{eq:phi-nlp}, to
\begin{equation}
 \frac{(-1)^m k}{2^{m+1}(m+1)(m+2)}\,a^n vL_v^{m+2},\label{eq:top-log-map}
\end{equation}
up to lower powers of $L_v$. Equation~\eqref{eq:top-log-map} raises the highest degree in $\mathcal L_J$ by two, so the crossed-channel bound limits the full $q_1$ polynomial to degree $n-2$ at order $a^n$, with negative degree meaning zero. The prefactor $\cH u^sM(s)e^{-\Gcol\mathcal L_J}$ and its reciprocal have degree at most $j$ at order $a^j$. Lower orders dressed by the prefactor therefore obey the same bound, and so do the coefficients of $(\log u)^0$ and $(\log u)^1$ in Eq.~\eqref{eq:direct-v-kernel}. This gives $B=a/3$ and $\cC=0$ at one loop, and $\deg_{\mathcal L_J}B|_{a^n}\le n-2$ for $n\ge2$. For $\cC$, let $c_n$ be the coefficient of $a^n\mathcal L_J^{n-1}$ with $n\ge2$. Since $s=a\mathcal L_J+O(a^2)$ and $\gamma_E+\psi(1-s)=-\sum_{j\ge1}\z_{j+1}s^j$, the $(\log u)^0$ part of Eq.~\eqref{eq:direct-v-kernel} contains $(c_n-\z_n/3)a^n\mathcal L_J^{n-1}$. The highest logarithm it produces in $\Phi$ at $u^0(\log u)^0$ is
\begin{equation*}
 \frac{(-1)^{n-1}}{2^nn(n+1)}\Big(c_n-\frac{\z_n}{3}\Big)a^nvL_v^{n+1}.
\end{equation*}
The crossed-channel OPE allows at most $n$ powers of $L_v$ at order $a^n$, so $c_n=\z_n/3$, which is Eq.~\eqref{eq:c-ll}. The values $c_2=\z_2/3$ and $c_3=\z_3/3$ in Eq.~\eqref{eq:input-c}, from Refs.~\cite{Kotikov:2004er,Eden:2012rr}, agree with this result, and $c_4=\z_4/3=\pi^4/270$ gives the $a^4\mathcal L_J^3$ term there. Lower powers of $\mathcal L_J$ in the four-loop $\cC$ enter beyond N$^3$LL. In $R_1$, the leading logarithms of $\cC(-\ell_b/2)$ cancel against $(a/3)[\gamma_E+\psi(1+X)]$.

\section{Relation to an alternative summation convention}
The generic LL, NLL, NNLL, and N$^3$LL sums of Ref.~\cite{Chen:2026lic} start at $n=1,1,2,2$, respectively, with boundary corrections fixed by the exact EEC. Our logarithmic projection uses $n=1,2,2,3$ and adds the full nonlogarithmic matching coefficient. In our normalization, lowering the NLL and N$^3$LL starting values in the four-tower truncation generates the constant polynomial
\begin{equation}
 c_{\mathrm{tail}}(a)=-\frac a{12}
 +a^2\left[-\frac18+\frac{7\pi^2}{96}+\frac{\z_3}{24}
 -\frac{\pi^2+12\z_3}{8N_c^2}\right].
 \label{eq:tail-boundary}
\end{equation}
Its $O(a)$ and $O(a^2)$ terms are the formal $n=1$ NLL and $n=2$ N$^3$LL values of the generic coefficients. The extended sum therefore requires the additive correction
\begin{align}
 \Delta c_{\NLP}(a)&=c_{\NLP}(a)-c_{\mathrm{tail}}(a)\nonumber\\
 &=\frac a{12}+a^2\left[-\frac58-\frac{3\pi^2}{32}
 +\frac{3\pi^2}{8}\log2+\frac{13\z_3}{48}
 +\frac{\pi^2+12\z_3}{8N_c^2}\right]+O(a^3).
 \label{eq:boundary-conversion}
\end{align}
The one-loop and nonplanar two-loop terms in $c_{\mathrm{tail}}+\Delta c_{\NLP}$ cancel, yielding the matching constant in Eq.~\eqref{eq:nlp-matching}. The two conventions agree through N$^3$LL. The three-loop constant still requires fixed-order matching.

\section{Fixed-order Bessel moments}
The fixed-order Bessel moments follow from the generating functions
\begin{align}
 G(s)&=\exp\!\left[sL_y+2\sum_{j\ge1}\frac{\z_{2j+1}}{2j+1}s^{2j+1}\right],\\
 \int_0^\infty\dd b\,bJ_0(b)(r\kappa)^s&=2sG(s),\qquad
 \int_0^\infty\frac{\dd b}{b}\,J_0(b)(r\kappa)^s=-\frac{G(s)}{2s},\label{eq:moment-generators}\\
 \int_0^\infty\frac{\dd b}{b}\,J_0(b)r^{-\alpha/2}(r\kappa)^s
 &=-\frac{e^{-\gamma_E\alpha}G(s-\alpha/2)}{2(s-\alpha/2)}.\label{eq:regulated-generator}
\end{align}
Derivatives with respect to $s$ generate powers of $\ell_b$. For the $\dd b/b$ moments without $r^{-\alpha/2}$, we take the Laurent finite part at $s=0$ after differentiating. In Eq.~\eqref{eq:regulated-generator}, we differentiate and set $s=0$ at fixed nonzero $\alpha$ before taking the finite part at $\alpha=0$. The factor $e^{-\gamma_E\alpha}$ shifts the moments by $L_y$-independent constants, which drop out of $[\cdots]_{\log}$.

\section{Plateau from the integral representation}
With $t=\ell_b$, $L=L_y$, and $J_L(t)=J_0(b_0e^{(L-t)/2})$, integration by parts with the Bessel equation rewrites the logarithmic part of Eq.~\eqref{eq:eec-nlp} as
\begin{equation}
 \frac{\cH}{2}\int_{-\infty}^{\infty}\dd t\,W\big[J_L-J_{L=0}\big],\quad W=S_b(R_0+R_1)-S_b''-\tfrac12S_b'''.\label{eq:w-integral}
\end{equation}
Primes denote $t$ derivatives. The difference $J_L-J_{L=0}$ implements $[\cdots]_{\log}$ and vanishes as $t\to\infty$, so the integral converges at each order and the regulator can be set to zero. At fixed order, the NLP expansion is a polynomial in $L$ and diverges as $L\to-\infty$. We define the plateau by taking $L\to-\infty$ first and then $a\to0^+$, in the sense of formal Sudakov-weighted perturbative asymptotics. We set $x=\sqrt a\,t$, keep the Gaussian $e^{-x^2/2}$ from $S_b$, and expand all other factors in $\sqrt a$ at fixed $x$, where $a\mathcal L_J=-at/2=O(\sqrt a)$. For each Gaussian-weighted coefficient, $J_L\to1$ as $L\to-\infty$, while the subtraction $J_{L=0}$ remains. This gives
\begin{equation}
 P_{\NLP}(a)=\frac{\cH}{2}\int_{-\infty}^{\infty}\dd t\,W\big[1-J_0(b_0e^{-t/2})\big]+c_{\NLP}(a),\label{eq:plateau-integral}
\end{equation}
where the expansion probes $t=O(a^{-1/2})$. When $a\mathcal L_J=O(1)$, the unexpanded kernel depends on the full forms of $B$ and $\cC$. In that region, the digamma factor $\psi(1+X)$ has poles on the integration contour. This larger scale also occurs at LP, where the extra measure $e^{-t}$ moves the Sudakov saddle to $t=(\Gcol-1)/\Gc\sim-1/a$.

Under the logarithmic degree bounds derived in the section on leading OPE logarithms, terms of order $a^n$ with $n\ge3$ in $B$ and $\cC$ contribute only at $O(a^{n/2})$ or beyond after the $\dd t$ integration, since $B$ multiplies $\ell_b/2+\gamma_E+\psi(1+X)$ while $\cC$ does not. Hence $B=a/3$ and $\cC=0$ at one loop, together with the $O(a^2)$ anomalous dimensions and OPE data, suffice for the $\sqrt a$ and $a$ terms. With $\Gc=a-\z_2a^2/2+O(a^3)$,
\begin{equation}
 W=e^{-x^2/2}\left[a\Big(1-\frac{x^2}{2}\Big)+a^{3/2}\Big(\frac{7x^3}{24}-\frac{3x}{4}\Big)\right]+O(a^2).
\end{equation}
Here $S_bR_0=e^{-x^2/2}[ax^2/2+a^{3/2}(x/2-5x^3/24)]$, $-S_b''=a(1-x^2)e^{-x^2/2}$, and $-S_b'''/2=-a^{3/2}(3x-x^3)e^{-x^2/2}/2$ at these orders. The nominal $O(\sqrt a)$ terms in $R_1$, $-at/6$ and $(a/3)t/2$ from $B$, cancel, leaving terms of order $a^{3/2}$. In units of $a^{3/2}x$, the contributions are $\z_2/12$ from $-\Gc t/6$, $1/4-\z_2/12$ from $Bt/2$, $\z_2/6$ from $(a/3)\psi(1+X)$, and $-\z_2/6$ from $\cC$, so $R_1=a^{3/2}x/4+O(a^2)$. With $1-J_0(b_0e^{-t/2})$ replaced by the step $\Theta(-t)$, the half-line integrals
\begin{equation}
 \int_{-\infty}^0\dd x\,e^{-x^2/2}\Big(1-\frac{x^2}{2}\Big)=\frac{\sqrt{\pi/2}}{2},\qquad
 \int_{-\infty}^0\dd x\,e^{-x^2/2}\Big(\frac{7x^3}{24}-\frac{3x}{4}\Big)=\frac16
\end{equation}
give the $\sqrt a$ and $a$ terms. The difference $\delta_J=1-J_0(b_0e^{-t/2})-\Theta(-t)$ is localized at $t=O(1)$, where $W=a+O(a^2)$ at fixed $t$. With $G_0(s)=G(s)|_{L_y=0}$ from the generating function above, $\int\dd t\,e^{st}\delta_J=[G_0(s)-1]/s$, which vanishes at $s=0$. Hence $\delta_J$ gives no correction through $O(a)$, and $c_{\NLP}$ starts at $a^2$. Therefore
\begin{equation}
 P_{\NLP}(a)=\frac{\sqrt{\pi/2}}{4}\sqrt a+\frac a{12}+O(a^{3/2}).\label{eq:plateau-expansion}
\end{equation}
As a cross-check, summing the NLP LL and NLL towers and then taking $L\to-\infty$ reproduces both terms.
\end{document}